\documentclass[journal]{IEEEtran}

\usepackage{cite}
\usepackage{amsmath,amssymb,amsfonts}
\usepackage{amsthm}
\usepackage{algorithmic}
\usepackage{graphicx}
\usepackage{textcomp}
\usepackage{balance}
\usepackage{xcolor}
\usepackage[utf8]{inputenc}
\usepackage{multicol}
\usepackage{bm}
\usepackage{tabularx}
\usepackage{makecell}
\usepackage{multirow}
\usepackage{booktabs}
\usepackage{hyperref}
\usepackage{tikz}
\usepackage{pgfplots}
\usepgfplotslibrary{groupplots}
\pgfplotsset{compat=1.18}
\usetikzlibrary{positioning, decorations.pathreplacing, calc}

\newtheorem{definition}{Definition}

\title{Welfarist Fair Generation Curtailment}

\author{%
\IEEEauthorblockN{Ilia~Shilov$^{\heartsuit}$,
Jonas~G.~Matt$^{\heartsuit}$,~\IEEEmembership{Student~Member,~IEEE,}
and Saverio~Bolognani,~\IEEEmembership{Member,~IEEE}}%

\thanks{%
\textit{(Corresponding author: Ilia Shilov.)}}%

\thanks{$^{\heartsuit}$These authors contributed equally to this work.}%

\thanks{The authors are with the Automatic Control Laboratory, ETH~Zurich, 8092 Zurich, Switzerland (e-mail: \{ishilov,jmatt,bsaverio\}@control.ee.ethz.ch).}%

\thanks{This work was supported by the Swiss National Science Foundation (grant 51NF40\_225155 NCCR Automation) and by the Swiss Federal Office of Energy (grant SI/502734 MAESTRO).}%

}

\begin{document}
\bstctlcite{IEEEexample:BSTcontrol}
\raggedbottom
\vfuzz=2pt
\allowdisplaybreaks

\maketitle

\begin{abstract}
This paper develops a comprehensive welfarist framework for fair active power curtailment to address the ad hoc nature of the variety of curtailment rules proposed in the literature, that is, the absence of a common foundation from which they can be derived, compared, or justified. We address this gap by modeling the curtailment decision as a social choice problem over feasible grid operating points and by deriving the allocation rule from a small set of axioms, each expressing an explicit stance on fairness and efficiency. We relax the assumption that utilities are comparable across prosumers, which current practice often makes implicitly and which is hard to justify in heterogeneous settings. This axiomatic approach singles out one allocation rule, the Kalai-Smorodinsky (KS) rule, and yields a unified view of existing curtailment schemes, which can be seen as instances of the KS rule that differ in the model of prosumers' utility and in two normative reference points. These components are thereby made explicit and auditable, as the reference points can be read as statements about grid access rights, and their choice should follow from regulatory objectives. Time-series simulations of distributed photovoltaic generation in a low-voltage testbed illustrate the implications of these choices.
\end{abstract}


\section{Introduction}
\label{sec:introduction}

The proliferation of distributed generation in local energy systems necessitates active power curtailment to respect grid operational constraints (in California, about 9\% of the potential output of new solar capacity is curtailed \cite{NOVAN2024102930}).
Grid operators face the problem of deciding which generators to curtail, and by how much, and this decision is guided by multiple (possibly conflicting) criteria. Firstly, the \emph{sustainability} of the power system, which calls for minimizing the total curtailment of renewable sources (in some cases, by law \cite{Schermeyer2018,EEG2017}). Secondly, \emph{fair grid access}, which regulations mandate to be non-discriminatory~\cite{EU2019_944} and society expects for a shared public resource like the power grid~\cite{Brockway2021}, as households already perceive grid congestion measures as a source of injustice~\cite{deWinkel2025}. Thirdly, \emph{investment promotion}, since curtailment schemes affect the profitability of renewable generation \cite{Cuenca2023}. All these criteria contribute to the definition of what can be called \emph{fair generation curtailment}.

The current literature addresses this challenge by proposing a variety of rules \cite{gebbran2021fair, lusis2019reducing, liu2020fairness,Borbath2024,Alam2024,Petrou2021,Poudel2023,Zhan2024,Vadavathi2024,Mukherjee2024,Gupta2024,Gupta2025}. Few of them have an axiomatic justification, and their ad-hoc nature can lead to undesirable outcomes (such as loss of efficiency and disincentivization of future investments) and little transparency \cite{stringer2021fair}. Indeed, the modeling assumptions embedded in the design of congestion management algorithms determine who bears the burden of grid limitations, often without an explicit normative justification \cite{deWinkel2024,deWinkel2026}.
The proposed rules reflect distinct fairness intuitions, yet their variety leaves designers without a clear procedure to choose a metric and to justify the corresponding fair objective \cite{soares2024review}. For example, metrics like Jain fairness or the Gini index can favor curtailment decisions that are not even weakly Pareto optimal, leading to system-wide inefficiency  \cite{chen2023guide,Hall2026WelfaristControlDesign}.

This paper argues that a \emph{principled approach} to fair curtailment is needed. It should start from explicit and auditable assumptions, and it should answer a question that the existing literature leaves open: on which principles should we grant usage of the grid? Which allocation rule should the grid operator use to distribute curtailment fairly, and what are its components?
We take a \emph{welfarist} stance \cite{shilov2025welfare,Matt2026PowerUp}, which views the curtailment decision as a social choice over feasible operating points, informed by prosumers' welfare, and we rely on key results from social choice theory \cite{Roberts1980} that state that the optimal decision must be determined via a social welfare function, whose form follows from a set of basic axioms and from a deliberate decision on how comparable the utilities of different agents are (their interpersonal comparability).

Specifically, we develop the proposed framework through the following contributions:
\begin{itemize}
    \item \emph{Interpersonal comparability.} We write the curtailment decision as a social choice problem and show that the admissible objectives (social welfare functions) are determined by how comparable the prosumers' utilities are assumed to be. We argue that the comparability implicitly assumed in current practice is hard to justify in heterogeneous settings, and we adopt cardinal non-comparability instead.
    \item \emph{Axiomatic allocation rule.} We identify the Kalai-Smorodinsky (KS) social welfare function~\cite{Kalai1975,Thomson1994} as the only allocation rule that satisfies cardinal non-comparability, weak Pareto efficiency, anonymity, and individual monotonicity. This rule has two crucial parameters that serve as references: a \emph{fallback} and a \emph{utopia}. Once those are fixed, the decision is a single-parameter optimization suitable for real-time operation.
    \item \emph{Unification of existing schemes.} We show that several curtailment schemes proposed in the literature, which curtail in proportion to generation, to export, or to financial benefit, impose a uniform export limit, or curtail all prosumers equally, are instances of the KS rule that differ only in the utility model and in the choice of the fallback and utopia references.
    \item \emph{Interpretation of the components.} This unified view shifts the focus from applying arbitrary fairness indices to making explicit, auditable design choices. We discuss what the fallback and utopia references translate to in terms of grid access rights, and how the choice of utility affects the allocation.
    \item \emph{Operation over time.} A realistic simulation study then shows how these choices behave in operation over time, and who gains and loses when the grid resources change.
\end{itemize}

A preliminary version of these results has been presented by the authors in the conference paper \cite{Matt2026PowerUp}.
The remainder is organized as follows. Section~\ref{sec:curtailment} formulates the curtailment decision problem. Section~\ref{sec:welfarism} introduces the welfarist axioms and the comparability classes, and motivates non-comparability for prosumer curtailment. Section~\ref{sec:ks} presents the KS curtailment rule, shows that existing schemes are instances of it, and discusses the choice of its components. Section~\ref{sec:simulations} reports the simulation study, and Section~\ref{sec:conclusion} concludes the paper.
\section{The Curtailment Decision Problem}
\label{sec:curtailment}

We consider a static curtailment decision at a specific time instant on a, for example,  distribution feeder with $N$ prosumers (photovoltaic (PV) generation and power demand).
Because of voltage, line current, and transformer limits, the grid may not support the concurrent injection of the available active power from all prosumers.
The operator must therefore set an \emph{operating envelope} $x_i$ for each prosumer, understood as the maximal active power that the prosumer is allowed to generate at that time, so that
\[
\forall i: \quad 0 \le p_i \le x_i \le \bar p_i,
\]
where $p_i$ is the power generation and $\bar p_i$ the potential power generation at that time, and $d_i \ge 0$ the local power demand of prosumer $i$. We denote by $p$, $x$, $\bar p$, $d$ the vectors obtained by stacking these quantities for all $N$ prosumers.

We represent the grid constraints via the nonlinear inequality $h(p) \le 0$, where $h:\mathbb{R}^N\to\mathbb{R}^M$ collects the $M$ operational limits of the feeder. For example, if $v_k(p)$ is the voltage magnitude at bus $k$ and $v^{\max}$ is the admissible upper bound, then the component $v_k(p)-v^{\max}\le 0$ represents the overvoltage limit at that bus. Note that $h$ also depends on the state of the grid at the decision time, including the (fixed) prosumer demands $d$, which are omitted from the notation.

We assume that the point $p=d$ (serving local demand only) is feasible, i.e., $h(d)\le 0$: the grid operates within limits if generators are only serving local demand. The set of all admissible envelopes is therefore
\[
\mathcal{X}\ :=\ \big\{\,x\in\mathbb{R}^N:\ h(x)\le 0,\ 0\le x\le \bar p\,\big\}.
\]
We assume that prosumers can independently reduce generation within an admissible envelope without violating network constraints, i.e., $\mathcal X$ is comprehensive: $x\in\mathcal X$ and $0\le y\le x$ imply $y\in\mathcal X$. If the network model does not have this property, $\mathcal X$ can be restricted to \emph{robust} operating envelopes~\cite{Liu2024}, i.e., to the vectors $x$ of individual limits such that every $y$ with $0\le y\le x$ satisfies the grid constraints.

For later use we introduce two derived quantities: the \emph{curtailed amount} $c_i:=\bar p_i-x_i$ and the \emph{export} $e_i:=\max\{x_i-d_i,0\}$ of prosumer $i$, collected in the vectors $c$ and $e$.

A \emph{curtailment scheme} is a selection rule that picks $x\in\mathcal{X}$.
It can be represented as an OPF problem
\begin{equation}\label{eq:curtailment}
    \begin{aligned}
        \text{maximize} \quad & W(x)\\
        \text{subject to} \quad & x \in \mathcal{X},
    \end{aligned}
\end{equation}
for some objective function $W: \mathcal{X} \to \mathbb{R}$ that we discuss next.
\section{Welfarist Curtailment}
\label{sec:welfarism}

We denote the \emph{utility} of agent (prosumer) $i$ by $u_i:\mathcal X\to\mathbb R$, so that $u_i(x)$ is the utility of agent $i$ under envelope $x$, and we define the \emph{utility profile} $u(x) = \big(u_1(x),\dots,u_N(x)\big)\in\mathbb R^N$. The set $\mathcal{U} = \{\,u(x)\in\mathbb R^N: x\in\mathcal X\,\}$ represents the utility profiles of all admissible envelopes. Selecting an operating envelope $x \in \mathcal{X}$ in \eqref{eq:curtailment} is a social choice problem: the designer must turn the profile $u(x)$ into a social ranking over feasible envelopes and select the best one. We first specify the utilities, and then the properties required of the social ranking.

\subsection{Prosumer utilities}
\label{subsec:utilities}

An envelope gives prosumer $i$ a \emph{generation} $x_i$ and, through it, a \emph{monetary benefit}
\begin{equation}\label{eq:money}
    m_i(x) := \pi^{\mathrm r}_i \min\{x_i, d_i\} + \pi^{\mathrm f}_i \max\{x_i - d_i, 0\},
\end{equation}
where $\pi^{\mathrm r}_i$ is the retail tariff and $\pi^{\mathrm f}_i$ the feed-in tariff of prosumer $i$: the power generated up to the local demand $d_i$ is self-consumed and avoids purchases from the grid, while the power generated beyond $d_i$ is exported and remunerated.

\begin{figure}[t]
    \centering
    \begin{tikzpicture}
\definecolor{color1}{HTML}{1a5478}
\definecolor{color2}{HTML}{d94a22}
\definecolor{grey}{HTML}{454545}
\begin{axis}[
    width=\columnwidth,
    height=5.2cm,
    axis lines=left,
    axis line style={grey},
    xmin=0, xmax=10.2,
    ymin=0, ymax=6.4,
    xlabel={granted generation $x_i$, $x_j$},
    ylabel={utility},
    label style={font=\scriptsize},
    tick label style={font=\scriptsize},
    xlabel style={yshift=2pt},
    ylabel style={yshift=-4pt},
    xtick={3,5.5,7.5,9},
    xticklabels={$d_i$,$d_j$,$\bar p_j$,$\bar p_i$},
    ytick={1,3.2},
    yticklabels={$\beta_i$,$\beta_j$},
    clip=false,
]

\addplot[grey, densely dotted] coordinates {(3,0) (3,3.7)};
\addplot[grey, densely dotted] coordinates {(5.5,0) (5.5,5.18)};

\addplot[color1, very thick] coordinates {(0,1) (3,3.7)}
    node[pos=0.5, sloped, below, font=\scriptsize, inner sep=2.5pt] {slope $\alpha_i\pi^{\mathrm r}_i$};
\addplot[color1, very thick] coordinates {(3,3.7) (9,5.5)}
    node[pos=0.72, sloped, below, font=\scriptsize, inner sep=2.5pt] {slope $\alpha_i\pi^{\mathrm f}_i$}
    node[pos=1, right, font=\scriptsize] {$u_i$};
\addplot[only marks, mark=*, mark size=1.8, color1] coordinates {(3,3.7)};

\addplot[color2, very thick] coordinates {(0,3.2) (5.5,5.18)}
    node[pos=0.5, sloped, above, font=\scriptsize, inner sep=2.5pt] {slope $\alpha_j\pi^{\mathrm r}_j$};
\addplot[color2, very thick] coordinates {(5.5,5.18) (7.5,5.42)}
    node[pos=0.5, sloped, above, font=\scriptsize, inner sep=2.5pt] {$\alpha_j\pi^{\mathrm f}_j$}
    node[pos=1, right, font=\scriptsize] {$u_j$};
\addplot[only marks, mark=*, mark size=1.8, color2] coordinates {(5.5,5.18)};

\end{axis}
\end{tikzpicture}
    \caption{The utilities \eqref{eq:utility} of two prosumers $i$ and $j$. Each is piecewise linear in the granted generation, with offset $\beta$ and a kink at the local demand $d$, where self-consumption turns into export. The slopes scale with the value of money $\alpha$, which differs between the two prosumers.}
    \label{fig:utility}
\end{figure}
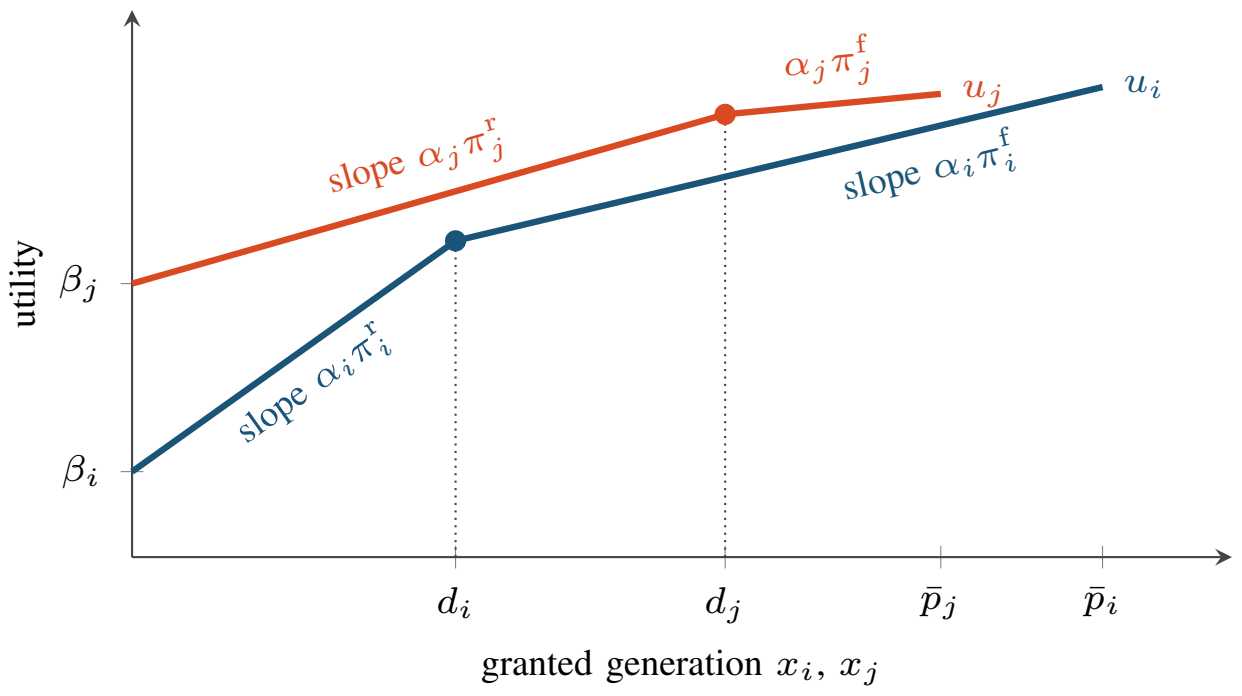

Neither quantity is the true utility of the prosumer. Since the amounts at stake in one curtailment decision are small, the utility that prosumer $i$ derives from the monetary benefit is well approximated by an affine function,
\begin{equation}\label{eq:utility}
    u_i(x) = \alpha_i\, m_i(x) + \beta_i,
\end{equation}
where the scale $\alpha_i>0$ is the value that prosumer $i$ attaches to one unit of money, and the offset $\beta_i$ is its utility at zero generation, when the entire demand is purchased from the grid. Both differ across prosumers: the same revenue matters more to lower-income households~\cite{Layard2008}, and the same monetary loss affects the rate of return of different investments unequally~\cite{Cuenca2023}. All utilities can thus be approximated by the shape shown in Fig.~\ref{fig:utility}: piecewise linear in $x_i$, with offset $\beta_i$ and a kink at the local demand $d_i$, where the slope changes from $\alpha_i\pi^{\mathrm r}_i$ (self-consumption) to $\alpha_i\pi^{\mathrm f}_i$ (export).

The operator does not know $\alpha_i$ and $\beta_i$: they are hard to measure, they may be withheld due to privacy concerns~\cite{MolinaMarkham2010} or strategically misreported~\cite{Gibbard1973}, and curtailment must in any case be based on objective, transparent and non-discriminatory criteria~\cite{EU2019_943}. The operator therefore needs to use a measurable proxy for the utility: either the \emph{generation proxy} $x_i$, which is often used, or the \emph{monetary proxy} $m_i(x)$, which differs from the utility only by the unknown scale and offset. In Section~\ref{subsec:comparability}, we discuss how the proposed framework accounts for this partial information about the true utilities.

\subsection{Welfarism and basic axioms}

We now formalize the social choice problem, following \cite{Roberts1980, dAspremontGevers2002, Sen1979}.

\begin{definition}
    A \emph{social preference relation} $\succeq_u$ is a complete and transitive ranking of envelopes in $\mathcal{X}$, given a utility profile $u(\cdot): \mathcal X \to \mathbb R^N$; $x \succeq_u y$ reads ``society weakly prefers $x$ to $y$ under profile $u$''.
\end{definition}

We first specify the basic properties (or axioms) that the social preference needs to satisfy, stated here informally (see \cite{shilov2025welfare} for a formal treatment): Weak Pareto (WP), Independence of Irrelevant Alternatives (IIA), and Continuity (C).
\begin{description}
    \item[WP]  If $u_i(x)>u_i(y)$ for all $i$, then $x\succ_u y$. WP guarantees ``efficiency'' of the allocation and rules out social preference relations that might not fully distribute the available utility.
    \item[IIA] The ranking between $x$ and $y$ depends only on $u(x)$ and $u(y)$.
    \item[C] For any $x \succ y$, there exists $\varepsilon > 0$ such that \mbox{$|u(x') - u(x)| < \varepsilon$} and $|u(y') - u(y)| < \varepsilon$ imply $x' \succ y'$. Small changes in the utility vectors at $x$ and $y$ do not reverse strict ranking.
\end{description}
Despite their simplicity, these axioms are critical for social choice problems and exclude common criteria. For example, a fairness metric such as the Gini index, which measures equality, can select a Pareto-dominated envelope.
We refer to \cite{Hall2026WelfaristControlDesign} for a discussion of the consequences of relaxing each of these axioms.

An additional property one might want to impose is Anonymity (A): for any permutation of the agents, the ranking remains the same. While it is a desirable fairness property, some curtailment regulations prescribe pre-determined priorities across different agents (for example, \cite{Dolan2014,Haque2016, syrtseva}), so in practice Anonymity may not always be appropriate.

Under (WP), (IIA) and (C), one can represent the social preference by a continuous social welfare function \cite{shilov2025welfare, Roberts1980}.

\begin{definition}[Social welfare function (SWF)]
A continuous function $W:\mathbb{R}^n\to\mathbb{R}$ is a social welfare function for the profile $u$ if, for all $x,y\in \mathcal{X}$,
\[
x \succeq_u y
\quad\Longleftrightarrow\quad
W\big(u(x)\big) \;\ge\; W\big(u(y)\big).
\]
\end{definition}

Welfarism therefore restricts the choice of the objective in the OPF \eqref{eq:curtailment} to functions of the form $W\big(u(x)\big)$. The exact form of $W$ is constrained by the information accepted about interpersonal comparison, which we formalize next.

\subsection{Interpersonal comparability}
\label{subsec:comparability}

Classic results from social choice theory \cite{Roberts1980, dAspremontGevers2002, Sen1979} show that, for the aforementioned axioms to be satisfied, the admissible SWF is largely determined by the level of \emph{interpersonal comparability} between individual utilities one is willing to assume, i.e., which statements involving utilities of different agents are meaningful. This is formalized through invariance of the SWF under transformations of individual utility scales. The designer first fixes a family $\Phi$ of transformations $\varphi=(\varphi_1,\dots,\varphi_n)$, with each $\varphi_i$ strictly increasing, such that the profiles $u$ and $\varphi\circ u := \big(\varphi_1\circ u_1,\dots,\varphi_n\circ u_n\big)$ are regarded as carrying the same information. The SWF is then required to be invariant under $\Phi$:
\begin{equation*}
W\big(u(x)\big) \ge W\big(u(y)\big)
\ \Longleftrightarrow\
W\big(\varphi\circ u(x)\big) \ge W\big(\varphi\circ u(y)\big),
\end{equation*}
for all $x,y\in \mathcal X$ and all $\varphi\in\Phi$. In this paper, we focus on the \emph{cardinal} comparability classes, which presuppose that each agent has a cardinal (interval-scale) utility. Table~\ref{tab:comparability} lists them from the strongest to the weakest, together with the comparisons they make meaningful and the SWFs they admit.

Under \emph{cardinal full comparability} (CFC), utilities are comparable across agents both in levels and in increments: statements such as $u_i(x)\ge u_j(y)$ and $u_i(x)-u_i(y)\ge u_j(z)-u_j(w)$ are meaningful, and one unit of utility has the same significance for all agents. The admissible SWFs are sums of average utility and a function $g$ that promotes equality, such as $g(z) = \gamma \min_i z_i$.
Under \emph{cardinal unit comparability} (CUC), only increments can be compared across agents, but levels cannot. The admissible SWFs are then weighted sums of the utility. The classical utilitarian rule, which minimizes total curtailment, belongs to both classes. In current curtailment practice, CFC or CUC are often implicitly assumed. As discussed in Section \ref{subsec:utilities}, this assumption is not justified if we can only measure generation or the monetary gain. This makes CFC and CUC hard to justify in heterogeneous residential settings without a detailed (and essentially impractical) calibration.

Under \emph{cardinal non-comparability} (CNC), utilities are cardinal for each agent but cannot be compared across agents, neither in levels nor in increments. Only statements about each agent separately are meaningful, such as $u_i(x)-u_i(y)\ge u_i(z)-u_i(w)$. This is the informational stance we adopt for prosumer curtailment. The CNC transformations $\varphi_i(t)=a_it+b_i$ are exactly those that relate the monetary proxy $m_i$ to the utility $u_i$ in \eqref{eq:utility}, so a CNC-invariant SWF ranks the envelopes in the same way on either: the unknown $\alpha_i$ and $\beta_i$ become irrelevant, and nothing is assumed about them beyond $\alpha_i>0$, i.e., ``more is better'' for each prosumer.
Furthermore, above the local demand $d_i$ the true utility is affine in $x_i$. Therefore, when the fallback is at least $d_i$, the generation proxy is also a valid proxy for the true utility under CNC.

Unfortunately, this robustness to partial information on the true utilities comes at a cost: under Weak Pareto, IIA and Continuity, CNC admits only dictatorial SWFs~\cite{Roberts1980}. However, a small amount of additional information in the form of reference envelopes, which relaxes IIA, is sufficient to produce a SWF, as shown in Section~\ref{sec:ks}.

\begin{table}[t]
    \centering
    \caption{Cardinal comparability classes and the SWFs admitted under Weak Pareto, IIA and Continuity ($a,a_i>0$, $b,b_i\in\mathbb R$)}
    \label{tab:comparability}
    \footnotesize
    \setlength{\tabcolsep}{4pt}
    \begin{tabular}{@{}lllp{40mm}@{}}
        \toprule
        Class & $\varphi_i(t)$ & What is comparable & Admissible SWF $W(u)$ \\
        \midrule
        CFC & $at+b$ & levels, increments & $\bar u + g(u-\bar u\mathbf 1)$, with $\bar u=\frac1n\sum_i u_i$,  $g$ homogeneous of degree 1~\cite{Roberts1980} \\
        CUC & $at+b_i$ & increments & $\sum_i c_i u_i$, $c_i\ge0$~\cite{dAspremontGevers2002} \\
        CNC & $a_it+b_i$ & nothing & dictatorial~\cite{Roberts1980}; with reference envelopes: Nash or KS (Section~\ref{sec:ks}) \\
        \bottomrule
    \end{tabular}
\end{table}
\section{The Kalai-Smorodinsky Curtailment Rule}
\label{sec:ks}

In order to derive a valid SWF for the case of cardinal non-comparability, we relax the IIA axiom to allow the designer to select two reference envelopes.

\begin{itemize}
    \item \textbf{Fallback envelope:} an envelope $x^0 \in \mathcal{X}$ that serves as a common ``worst-case'' benchmark (e.g., $x_i = 0$ or $x_i = d_i$).
    This envelope guarantees a feasible grid state, and yields a fallback utility profile $u^0 := u(x^0)$ for the agents.
    We are then interested only in comparing envelopes that improve on $x^0$ for all agents.
    \item \textbf{Utopia envelope:} a point $x^{\max}$ with the coordinate-wise maximal utilities $u_i^{\max} := u_i(x^{\max}) = \sup\{u_i(x) : x\in \mathcal{X}\}$, the best each agent could hope for; it need not be feasible for all agents simultaneously (and it typically won't be).
\end{itemize}

\begin{definition}[KS solution]
\label{def:KS}
The KS solution is the envelope $x^{\mathrm{KS}}\in\mathcal X$ that grants every agent the same fraction $\lambda$ of the gain from the fallback to the utopia,
\begin{equation}
    \frac{u_i(x^{\mathrm{KS}}) - u^0_i}{u^{\max}_i - u^0_i} = \lambda, \qquad \forall i \in N, \label{eq:KS_equalratio}
\end{equation}
with the largest $\lambda \in [0,1]$ for which such an envelope is admissible.
\end{definition}

The KS solution maximizes the relative maximin SWF~\cite{Sprumont2013}
\begin{equation}
\label{eq:KSW}
    W^{\mathrm{KS}}\big(u(x)\big) := \min_{i \in N} \frac{u_i(x) - u_i^0}{u_i^{\max} - u_i^0},
\end{equation}
i.e., the smallest relative gain from the fallback toward the utopia across all agents. Since $\mathcal X$ is comprehensive and each $u_i$ is increasing in $x_i$, the envelope that grants every agent exactly the maximal value of \eqref{eq:KSW} is admissible.
The social welfare function \eqref{eq:KSW} may have other maximizers, which grant some agents a larger fraction and which a leximin refinement~\cite{Sprumont2013} would select. This refinement is strongly Pareto efficient, but it violates Continuity and Individual Monotonicity (defined below) and requires a sequence of optimizations. The KS solution \eqref{eq:KS_equalratio} is only weakly Pareto efficient~\cite{Thomson1994}, but it preserves both axioms and, through the common fraction $\lambda$, turns the curtailment problem \eqref{eq:curtailment} into a single-parameter optimization that is scalable for real-time grid operations.

Under the assumption of a comprehensive domain, the KS rule is the unique solution that satisfies Weak Pareto, CNC invariance, Continuity, Anonymity, and an additional axiom of Individual Monotonicity (IM)~\cite{Kalai1975,Conley1991,Thomson1994}, defined as follows:

\begin{description}
    \item[IM] If the feasible set expands from $\mathcal{U}$ to $\mathcal{U}'$ such that agent $i$'s utopia point improves or remains the same, while all other agents' utopia points remain fixed ($u_j^{\max}(\mathcal{U}') = u_j^{\max}(\mathcal{U})$ for $j \neq i$), then agent $i$ must not receive less utility: $u_i(\mathcal{U}') \ge u_i(\mathcal{U})$.
\end{description}

IM has two consequences for curtailment, which we illustrate in Section~\ref{subsec:monotonicity}. First, if the feasible set expands while all utopia points remain fixed, as when a grid reinforcement or a flexible load relieves congestion, IM applies to every agent, and no prosumer receives less. Second, if a prosumer improves their own utopia point, for example by installing a larger PV system, their utility does not decrease, which makes the KS rule particularly suited for promoting investments. In this second case IM protects only the investing prosumer: since the grid capacity is shared, raising one utopia point may result in a larger curtailment of the others, which may be at odds with some ethical positions.

\begin{figure}[t]
    \centering
    \begin{tikzpicture}
\begin{groupplot}[
    group style={
        group size=2 by 1,
        horizontal sep=1cm,
        vertical sep=1cm
    },
    width=5cm,
    height=5cm,
    axis lines=left,
    xmin=0, xmax=4.3,
    ymin=0, ymax=4.3,
    xlabel={$u_1$},
    ylabel={$u_2$},
    label style={font=\scriptsize},
    tick label style={font=\scriptsize},
    grid=both,
    legend style={
        at={(1.1,-0.3)},
        anchor=north,
        legend columns=4,
        column sep=.2cm,
        font=\scriptsize
    }
]

\definecolor{color1}{HTML}{1a5478}
\definecolor{color2}{HTML}{d94a22}
\definecolor{color3}{HTML}{6ca133}
\definecolor{color4}{HTML}{62b2bf}
\definecolor{color5}{HTML}{d8a959}
\definecolor{grey}{HTML}{454545}

\nextgroupplot[
    legend entries={Pareto frontier,Utopia,Nash,Kalai-Smorodinsky},
    legend image post style={scale=1.0},
]

\addplot[grey, thick] coordinates {(0,4) (4,1)};
\addplot[only marks, mark=*, mark size=3, draw=color5, fill=color5] coordinates {(4,4)};
\addplot[only marks, mark=square*, mark size=2.2, draw=color2, fill=color2] coordinates {(2.67,2)};
\addplot[only marks, mark=triangle*, mark size=3.5, draw=color1, fill=color1] coordinates {(2.286,2.286)};

\addplot[grey, thick] coordinates {(4,0) (4,1)};
\addplot[black, dashed] coordinates {(0,0) (4,4)};

\nextgroupplot[
]

\addplot[only marks, mark=*, mark size=3, draw=color5, fill=color5] coordinates {(4,4)};
\addplot[only marks, mark=square*, mark size=2.2, draw=color2, fill=color2] coordinates {(2.4,3)};
\addplot[only marks, mark=triangle*, mark size=3.5, draw=color1, fill=color1] coordinates {(2.67,2.67)};

\addplot[black, dotted] coordinates {(0,4) (4,1)};
\addplot[grey, thick] coordinates {(0,4) (2,3.5)};
\addplot[grey, thick] coordinates {(2,3.5) (4,1)};
\addplot[grey, thick] coordinates {(4,0) (4,1)};
\addplot[black, dashed] coordinates {(0,0) (4,4)};

\end{groupplot}
\end{tikzpicture}
    \caption{Nash vs.\ KS. \textit{Left:} Original Pareto frontier and solutions for a two-agent problem. \textit{Right:} Expanded Pareto frontier with the same utopia point. Nash moves to a point with lower \(u_1\) and higher \(u_2\), while KS moves up the fallback--utopia line and improves both utilities.
    }
    \label{fig:NashKS}
\end{figure}
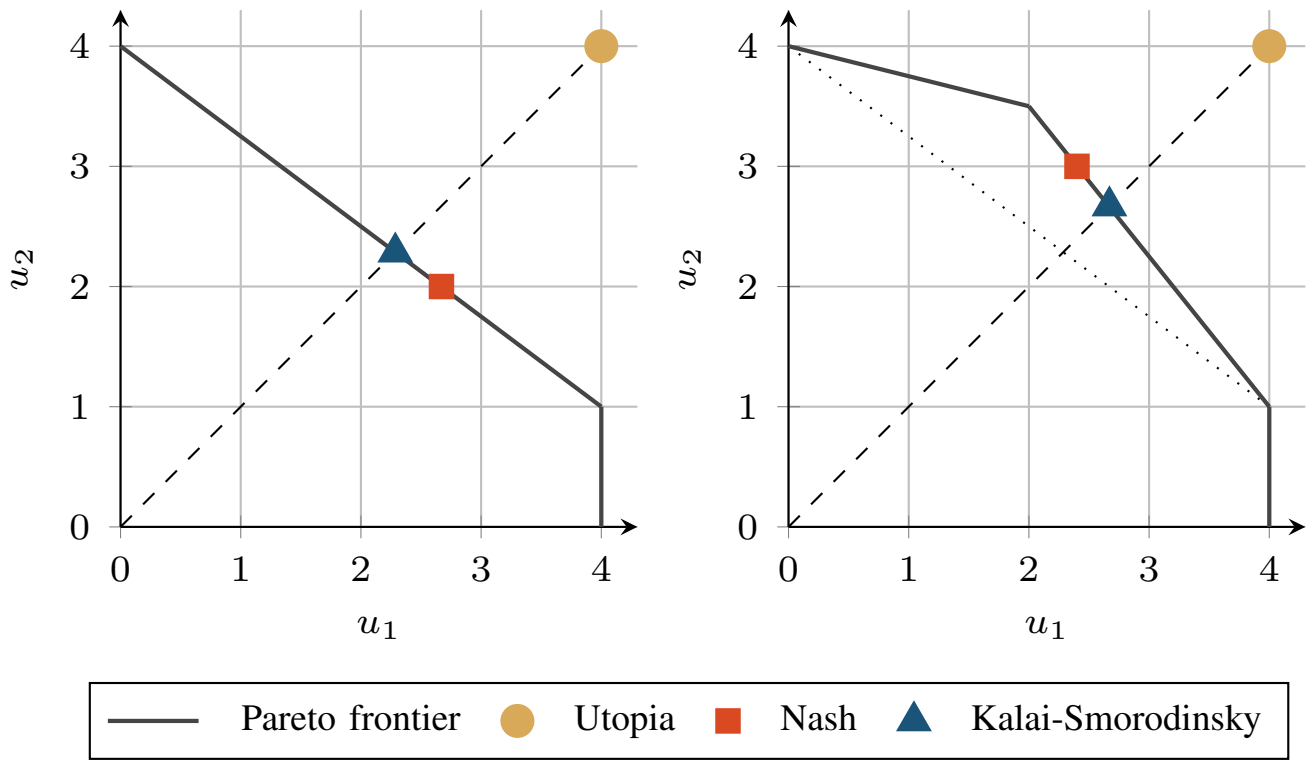

A prominent CNC-invariant alternative to the KS rule is the Nash product:
\begin{equation}\label{eq:NashW}
    W^{\mathrm{Nash}}\big(u(x)\big) = \prod_{i \in N}(u_i(x) - u_i^0).
\end{equation}
The Nash rule satisfies Weak Pareto, CNC invariance, Continuity, and Anonymity, and a milder relaxation of IIA than the KS rule does (it requires only the fallback $x^0$, not the utopia). However, it violates IM: in a curtailment context, a Nash-based rule (which has been proposed in the literature, see OF-Fair in~\cite{Petrou2020} or the proportional-fairness allocation in~\cite{Liu2024})
could ``punish'' a prosumer by granting a smaller envelope following a grid expansion that was intended to benefit them (Fig.~\ref{fig:NashKS}).

\begin{table}[t]
    \centering
    \caption{Existing fairness schemes as KS solutions: utility proxy (Section~\ref{subsec:utilities}) and reference envelopes (Section~\ref{sec:references}).}
    \label{tab:KSsummary}
    \footnotesize
    \begin{tabular}{@{}p{30mm}ccc@{}}
        \toprule
        & Proxy & Fallback $u^0_i$ & Utopia $u^{\max}_i$ \\
        \midrule
        Proportional Generation
        & generation & $0$ & $\bar p_i$ \\
        \addlinespace[2pt]
        Proportional Export
        & either & $d_i$ & $\bar p_i$ \\
        \addlinespace[2pt]
        Egalitarian Export
        & either & $d_i$ & $d_i+K$ \\
        \addlinespace[2pt]
        Egalitarian Curtailment
        & generation & $\bar p_i -\underline{c}$ & $\bar p_i$ \\
        \addlinespace[2pt]
        Proportional Revenue
        & monetary & $0$ & $m_i(\bar p)$ \\
        \bottomrule
    \end{tabular}
\end{table}

\subsection{Existing fairness schemes as KS solutions}
\label{sec:unification}

We now revisit several curtailment schemes proposed in the literature and show that each is a KS allocation for a specific choice of the utility proxy (generation or monetary, Section~\ref{subsec:utilities}) and of the fallback and utopia envelopes.
Table~\ref{tab:KSsummary} summarizes the unification: each scheme maximizes the corresponding KS ratio \eqref{eq:KS_equalratio} subject to feasibility. This unification demonstrates that these schemes share the same underlying axioms, but differ in the utility proxy and in their normative definitions of the fallback and utopia envelopes, which we discuss in Section~\ref{sec:references}.

\smallskip
\noindent\textbf{Proportional Generation} \cite[OPF-Generation]{liu2020fairness}, \cite[proportionally fair generation]{Zhan2024}, \cite[Proportional]{Mukherjee2024}, \cite{UoM2023fairnessDOE}.\label{subsec:opf_generation}
Every prosumer is granted the same fraction of their available generation. This is the KS rule with the generation proxy, the fallback $x^0_i=0$ (no generation), and the utopia $x^{\max}_i=\bar p_i$ (the available generation):
\begin{equation*}
    \lambda = \frac{x_i}{\bar p_i}, \qquad \forall i \in N.
\end{equation*}

\smallskip
\noindent\textbf{Proportional Export} \cite[OPF-Export]{liu2020fairness}, \cite[proportionally fair export]{Zhan2024}, \cite[proportional PVC redistribution]{gebbran2021fair}.\label{subsec:opf_export}
Self-consumption is not curtailed, and every prosumer is granted the same fraction of their export capability $\bar{p}_i - d_i$. This is the KS rule with either proxy, the fallback $x^0_i=d_i$ (the local demand), and the utopia $x^{\max}_i=\bar p_i$:
\begin{equation*}
    \lambda = \frac{x_i - d_i}{\bar{p}_i - d_i}, \qquad \forall i \in N,
\end{equation*}
so exporting prosumers share a common fractional progress from load toward potential.

\smallskip
\noindent\textbf{Egalitarian Export} \cite[uniform dynamic PVC redistribution]{gebbran2021fair}, \cite{UoM2023fairnessDOE}.\label{subsec:uniform_export}
Every prosumer is granted the same absolute export, through a common cap on export. This is the KS rule with either proxy, the fallback $x^0_i=d_i$, and the normative utopia $x^{\max}_i=d_i+K$, where $K$ is a common export entitlement, above which envelopes are not considered:
\begin{equation*}
    \lambda = \frac{x_i - d_i}{(d_i + K) - d_i} = \frac{x_i - d_i}{K}, \qquad \forall i \in N,
\end{equation*}
so all exports equal $\lambda K$.

\smallskip
\noindent\textbf{Egalitarian Curtailment} \cite[egalitarian PVC redistribution]{gebbran2021fair}, \cite[fair generation]{Zhan2024}, \cite[Egalitarian]{Mukherjee2024}, \cite{Tonkoski2011,Alyami2014,Latif2016,UoM2023fairnessDOE}.\label{subsec:egalitarian}
Every prosumer is curtailed by the same absolute amount $c_i = \bar{p}_i - x_i$. This is the KS rule with the generation proxy, the fallback $x^0_i=\bar{p}_i - \underline{c}$, where $\underline{c}$ is a common reference curtailment level, and the utopia $x^{\max}_i=\bar p_i$:
\begin{equation*}
    \lambda = \frac{x_i - (\bar{p}_i - \underline{c})}{\underline{c}} = 1 - \frac{c_i}{\underline{c}}, \qquad \forall i \in N,
\end{equation*}
so a common $\lambda$ entails an identical curtailment $c_i$ for all agents. This demonstrates an implicit assumption: the fallback envelope $x^0=\bar p-\underline{c}\,\mathbf 1$ must be feasible, which requires a reference level $\underline{c}$ large enough to yield a feasible grid state, yet no larger than the smallest available generation $\min_i \bar p_i$. When the two requirements conflict, equal absolute curtailment is not achievable and small installations must be capped at zero~\cite{gebbran2021fair}.

\smallskip
\noindent\textbf{Proportional Revenue} \cite[OPF-Financial]{liu2020fairness}, \cite[proportionally fair revenue]{Zhan2024}, \cite[Financial]{Mukherjee2024}.\label{subsec:opf_financial}
Every prosumer is granted the same fraction of their potential monetary benefit. This is the KS rule with the monetary proxy, the fallback $x^0_i=0$, and the utopia $x^{\max}_i=\bar p_i$:
\begin{equation*}
    \lambda = \frac{m_i(x)}{m_i(\bar p)}, \qquad \forall i \in N,
\end{equation*}
so prosumers share a common fraction of the avoided purchases and export remuneration \eqref{eq:money} that their available generation could earn them.

\subsection{Choice of the components}
\label{sec:references}
Which references and utility to apply is ultimately a regulatory decision that requires a transparent process involving the operator, the regulator and the prosumers. Our framework reduces it to three interpretable, auditable quantities.

\smallskip
\noindent\textbf{Fallback.} The fallback is the envelope that the operator guarantees regardless of the competing requests, i.e., a grid access right. Zero generation (Proportional Generation, Proportional Revenue) grants no right beyond the connection; the local demand $d_i$ (Proportional Export, Egalitarian Export) protects self-consumption, in line with the right of active customers to consume their own generation \cite{EU2019_944}; the egalitarian reference $\bar p_i-\underline{c}$ protects an equal share of the curtailment burden rather than an access level. Since comparisons are only made among envelopes that weakly Pareto improve on $x^0$, a feasible fallback is never violated by the KS rule: it acts as a protected floor.

\smallskip
\noindent\textbf{Utopia.} The utopia is what each prosumer would claim if there was no need to share the grid: the available generation $\bar p_i$, or a normative entitlement $d_i+K$ (Egalitarian Export), which caps the claim and thereby the influence of installation size: investments in generation enlarge the utopia $\bar p_i$ (see IM above) but leave the entitlement $d_i+K$ unchanged.

\smallskip
\noindent\textbf{Utility.} The choice between the generation and the monetary proxy of Section~\ref{subsec:utilities} matters only when the fallback lies below the local demand. Above $d_i$ both are affine in $x_i$ (Fig.~\ref{fig:utility}), so with the fallback $d_i$ they yield the same rule, Proportional Export, regardless of the tariffs. With the fallback at zero, instead, Proportional Revenue differs from Proportional Generation through the kink at $d_i$, as equal fractions of generation are not equal fractions of monetary benefit.
\section{Simulations}\label{sec:simulations}

The discussed curtailment schemes are evaluated on a 6-bus low-voltage power grid testbed representing a neighborhood in the Swiss municipality of Walenstadt, with five prosumers connected at different buses and the external medium-voltage grid modeled as a slack bus. All simulations are performed using the balanced AC power flow solver of \texttt{pandapower} \cite{pandapower}, with zero reactive power at all buses and voltage magnitudes constrained within 0.95~p.u.\ and 1.05~p.u. The external-grid voltage is constant at $1.048$~p.u.

Every result below uses a slice of the same month of demand and generation data (June~2024, at 15-minute resolution): the snapshot of Section~\ref{subsec:snapshot} is one instant from the day of Section~\ref{subsec:24h}, which is itself one day of the month studied in Sections~\ref{subsec:aggregation} and~\ref{subsec:monotonicity}. Demand is taken from a public dataset of Swiss residential smart meters \cite{kaiser2026dataset}, selecting for each node households that match the nominal demand in the Walenstadt model. Generation is derived from plane-of-array irradiance at five nearby locations, taken from the Open-Meteo archive \cite{openmeteo} and converted into active power generation with standard models.

Prosumer~4 additionally charges an electric vehicle for four hours every evening at $7$~kW (we study the effect of flexible charging in Section~\ref{subsec:monotonicity}). Over the month, the available PV energy is $7.83$~MWh against $10.96$~MWh of demand.

We implement the five KS curtailment schemes of Table~\ref{tab:KSsummary} and the utilitarian SWF $W(u)=\sum_{i} u_i$ of Table~\ref{tab:comparability} applied to the generation proxy, which minimizes total curtailment (OPF-Total in \cite{liu2020fairness}, OF-Total in \cite{Petrou2020}, Technical in \cite{Alam2024}, also adopted in \cite{Dolan2014, Haque2016, Schermeyer2018}). The monetary proxy \eqref{eq:money} is evaluated with a retail tariff $\pi^{\mathrm r}_i=0.30$~CHF/kWh and a feed-in tariff $\pi^{\mathrm f}_i=0.10$~CHF/kWh for all prosumers.

\subsection{Snapshot comparison}
\label{subsec:snapshot}

\begin{figure*}[t]
    \centering
    \includegraphics[scale=0.97]{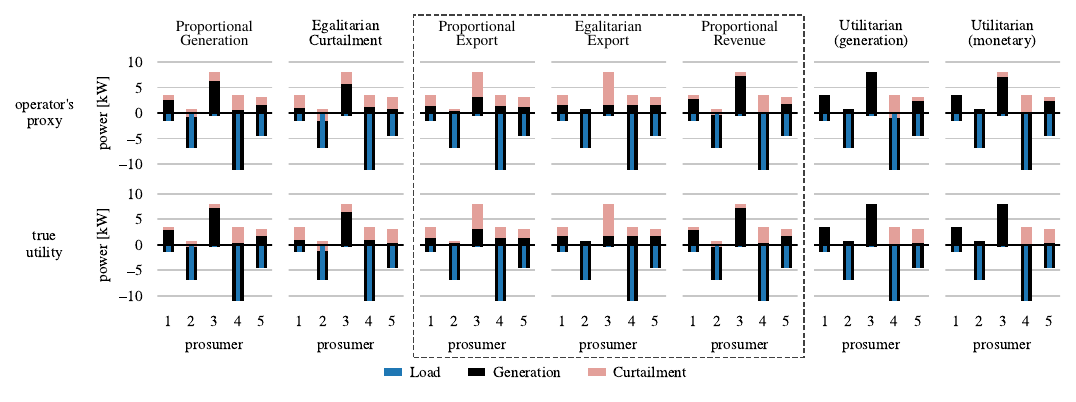}
    \caption{Curtailment decisions at the snapshot (24~June, 12~p.m.) for the five KS schemes of Table~\ref{tab:KSsummary} and the utilitarian rule. \textit{Top row:} the operator's envelope, computed from its proxy (the monetary proxy for Proportional Revenue and for the last column, the generation proxy for the other rules). \textit{Bottom row:} the envelope that the same rule selects on the true utility \eqref{eq:utility}. Demand is drawn below the axis and the available generation is stacked on top of it, so that the part above the axis is exported power. Dashed box: the rules for which the two rows coincide, so that the proxy reproduces the fair decision.}
    \label{fig:bar-demo}
\end{figure*}

The top row of Fig.~\ref{fig:bar-demo} shows the operator's decisions at one time instant, 24~June at 12~p.m., when $43.7$~kW of generation is available against $24.6$~kW of local demand. Under Proportional Generation, prosumers are curtailed proportionally to their potential generation, which takes zero generation as the worst-case benchmark; prosumer~2 is thereby allowed to produce less than its own demand. Under Proportional Export, exports are curtailed proportionally and self-consumption is a ``right'' granted to every prosumer. Under Egalitarian Export, prosumers enjoy the same absolute right to export, independently of self-consumption and potential generation. Under Egalitarian Curtailment, prosumers are curtailed equally in absolute terms, even at the expense of self-consumption. Proportional Revenue grants every prosumer the same fraction of their potential monetary benefit, including self-consumption. Since a self-consumed kWh is worth three exported ones, prosumers with a large local demand reach that fraction with a smaller share of their generation. The utilitarian rule curtails the least but treats prosumers very unequally, based on their electric distance from the substation: prosumers~4 and~5 bear the entire curtailment.

\subsection{Decisions under the true utilities}
\label{subsec:proxy-experiment}

We now test numerically, on the same snapshot, which rules are invariant to ignorance of the true utilities. These are modeled by \eqref{eq:utility} with the tariffs above and one realization of the unknown parameters. The value of money $\alpha_i$ is drawn independently for each prosumer as $\alpha=(0.68,\,0.90,\,2.71,\,1.49,\,0.37)$; the offsets $\beta_i$ need not be specified, as they affect none of the rules below.

For each rule we compare the envelope that the operator computes from its proxy with the envelope that the same rule selects on the true utility.
Robustness to the unknown utility requires two things: a rule that does not rely on interpersonal comparisons (is compatible with CNC), \emph{and} a proxy that is accurate, up to an affine transformation, between the fallback and the utopia.

The bottom row of Fig.~\ref{fig:bar-demo} reports the comparison. Proportional Export, Egalitarian Export, and Proportional Revenue yield the same decision on the proxy and the true utilities. All three are CNC rules whose proxy is an affine transformation of the utility on the range that the rule compares: the monetary proxy everywhere, and both proxies above the local demand $d_i$.
Proportional Generation and Egalitarian Curtailment, on the other hand, yield different decisions on the true utilities, because the range they compare contains the kink at $d_i$, which the generation proxy misses. The utilitarian rule fails on all proxies because it assumes CUC.

\subsection{Full 24-hour simulation}
\label{subsec:24h}

\begin{figure}[t]
    \centering
    \includegraphics[scale=0.97]{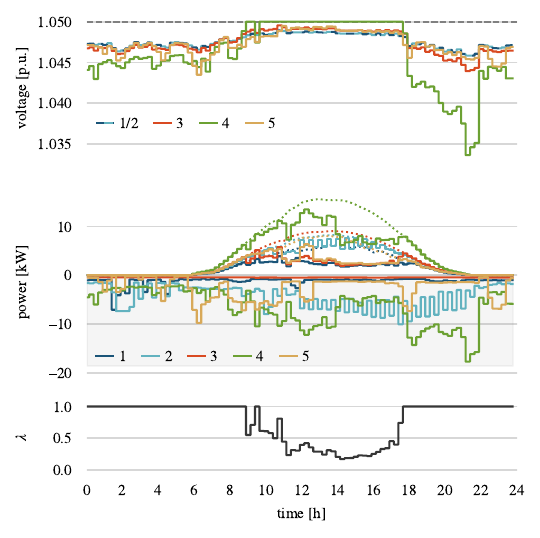}
    \caption{24-hour profiles resulting from Proportional Export (KS on export shares). \textit{Top:} voltages at the prosumer buses, against the 1.05~p.u.\ limit. \textit{Middle:} available generation (dotted), generation after curtailment (solid, positive), and demand (solid, negative) for each prosumer. \textit{Bottom:} the common export share $\lambda$ granted to the prosumers.}
    \label{fig:24h}
\end{figure}

Fig.~\ref{fig:24h} shows Proportional Export (Section~\ref{subsec:opf_export}) over the whole day: the voltage magnitudes at the prosumer buses (top), the available PV generation, the curtailed generation, and the demand of each prosumer (middle), and the common export share $\lambda=(x_i - d_i)/(\bar{p}_i - d_i)$ granted to all prosumers (bottom), which falls to $0.17$ at the midday peak. There, the voltage at bus 4 reaches the upper feasibility boundary: no prosumer can be granted more generation without curtailing another, so the allocation is weakly Pareto efficient in the sense of Definition~\ref{def:KS}, and the computed $\lambda$ is the largest common export share the network admits.

\subsection{Per-step fairness does not aggregate}
\label{subsec:aggregation}

We investigate numerically how the per-step decisions accumulate over the month. Let $\mathcal{T}=\{1,\dots,T\}$ index the dispatch steps, each of length $\Delta$, and let $x^t$ be the KS envelope at step $t$, with step-specific references $u^{0,t}$, $u^{\max,t}$ and common ratio $\lambda_t$ from \eqref{eq:KS_equalratio}. We are interested in how each prosumer's accumulated utility relates to its accumulated fallback and its utopia. Writing $U_i:=\sum_{t}(u^t_i(x^t)-u^{0,t}_i)\Delta$ and $G_i:=\sum_{t}(u^{\max,t}_i-u^{0,t}_i)\Delta$, substituting \eqref{eq:KS_equalratio} at every step and dividing by $G_i$ gives
\begin{equation}\label{eq:aggregation}
    \Lambda_i \;:=\; \frac{U_i}{G_i} \;=\; \sum_{t\in\mathcal T} w^t_i\,\lambda_t,
    \qquad
    w^t_i:=\frac{\bigl(u^{\max,t}_i-u^{0,t}_i\bigr)\Delta}{G_i},
\end{equation}
with $w^t_i\ge 0$ and $\sum_t w^t_i=1$. The aggregated ratio $\Lambda_i$ is thus a weighted average of \emph{one common} sequence $\lambda_t$, which each prosumer weights by its own normalized utopia gaps. The per-step solution is therefore not in general a KS solution of the aggregated problem. The weights coincide across prosumers, and the aggregate is again a KS solution, if and only if the utopia gaps of the prosumers remain proportional to one another at each time step.

\begin{figure*}[t]
    \centering
    \includegraphics[scale=0.97]{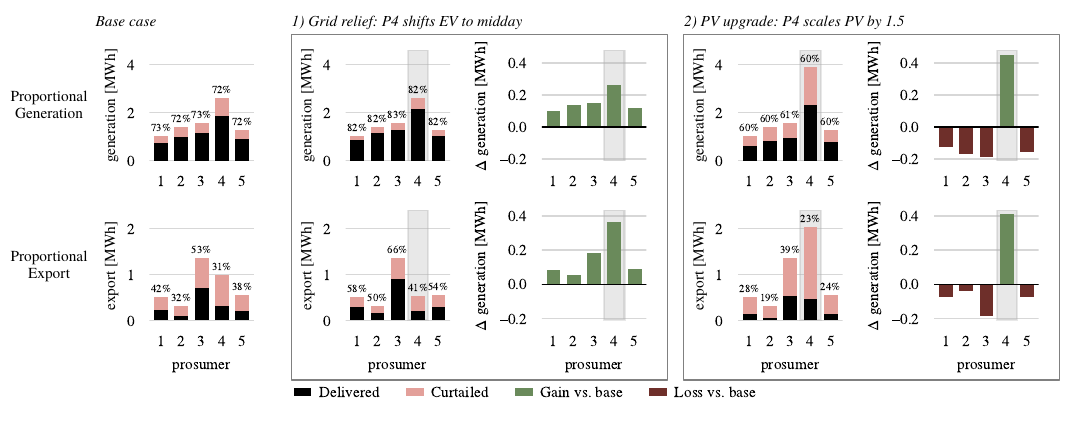}
    \caption{Monthly outcomes under Proportional Generation (top) and Proportional Export (bottom). The leftmost column is the common base case; each box shows one scenario's outcome and the resulting change in delivered generation. Curtailment is shown in the appropriate quantity: generation (top) and export (bottom). Percentages give the granted share of each prosumer's potential.}
    \label{fig:axioms}
\end{figure*}

The month-long simulation illustrates both cases. Under Proportional Generation ($u^0_i=0$, $u^{\max}_i=\bar p_i$) the utopia gaps are the available generations $\bar p^t_i$, and these are close to proportional across the five roofs, since the nearby, similarly oriented installations follow the same diurnal shape up to a scaling factor. The horizon ratios end up close together, $\Lambda_i \in [0.72,\,0.73]$, so the per-step allocation is nearly the KS allocation of the month as a whole. Under Proportional Export ($u^0_i=d_i$, $u^{\max}_i=\bar p_i$) the gaps are $\bar p^t_i-d^t_i$, and subtracting the demands destroys the proportionality. The accumulated ratios spread accordingly, $\Lambda_i \in [0.31,\,0.53]$, and the per-step allocation is far from the KS allocation of the month. The leftmost column of Fig.~\ref{fig:axioms} shows the same contrast: the percentages above its bars are the granted shares $\Lambda_i$.

\subsection{Monotonicity in operation}
\label{subsec:monotonicity}

We now turn to the two monotonicity properties, each evaluated by running the same month twice and comparing the outcomes.

\subsubsection{Grid relief}

The first case concerns changes that relax the grid constraints but keep the references unchanged. This is the situation of Fig.~\ref{fig:NashKS}: because the KS solution moves along the fallback--utopia segment, an enlargement of the feasible set with unchanged references can only increase the attainable $\lambda$ and therefore improves all prosumers simultaneously, which is the property that the Nash rule lacks.

Assume that the evening EV charge of prosumer~4 is moved to $12{:}00$. Charging at midday absorbs PV locally when the feeder is congested, which effectively relaxes the voltage constraints by relieving congestion.

All five prosumers gain under both fallbacks (Fig.~\ref{fig:axioms}, first box). Prosumer~4 benefits the most and is rewarded for the congestion relief that it provided.

\subsubsection{PV upgrade}

Individual monotonicity (Section~\ref{sec:ks}) requires that a prosumer whose utopia improves is not made worse off; it makes no statement about the other prosumers. Assume that prosumer~4 enlarges their array by 50\%, so that $\bar p^t_4$ grows while all other references stay fixed. Prosumer~4 gains delivered generation under both fallbacks, while every other prosumer loses (Fig.~\ref{fig:axioms}, second box): the investment incentive that distinguishes KS from the Nash rule can come at the expense of the remaining prosumers. Here the effect is aggravated by location, as prosumer~4 sits at the electrically weakest bus.
\section{Conclusion}\label{sec:conclusion}

This work provides a welfarist framework for fair generation curtailment. By modeling the operator's decision as an axiomatic social choice problem, we argued that the comparability implicit in current practice is hard to justify when the prosumers' utilities are known only up to an individual scale and offset. Without it, classical results single out one rule, the Kalai-Smorodinsky (KS) solution, which grants every prosumer the same fraction of the way from a fallback to a utopia. This rule needs no interpersonal comparability of utilities, hence no estimate of the economic value of power for heterogeneous consumers, and it reduces fair curtailment to a single-parameter optimization suitable for real-time operation.

We used this rule to construct a unifying framework, and showed that many curtailment schemes proposed in the literature are instances of the KS solution. They differ only in the utility proxy and in the two references, which thereby become explicit and explainable design decisions: the \emph{fallback} is the access right that the operator guarantees, the \emph{utopia} is the claim of each prosumer. Simulations demonstrate what these decisions imply in operation. A scheme is robust to the unknown utilities only if its proxy is accurate, up to scale and offset, between its two references. Fairness at each step does not accumulate into fairness over a month, unless the distances between fallback and utopia of the prosumers stay proportional to one another. Finally, relieving the grid benefits all prosumers, whereas a larger installation benefits its owner, possibly at the expense of the others.

Future work includes social welfare optimization in an online setting that accounts for the accumulated curtailment of each prosumer over time (a problem that has been studied in \cite{Moring2024}), and how social objectives, such as promoting investment or protecting vulnerable consumers, should dictate the references of Section~\ref{sec:references}. A further direction is to let prosumers trade their operating envelopes after a fair allocation has been made, as in the limit exchange market of \cite{Vassallo2026PSCC}, with the KS envelope serving as the initial endowment. Finally, the framework only accounts for prosumers: households without PV enter the problem as fixed demand, although they also bear the costs and benefits of curtailment decisions \cite{deWinkel2026PSCC}, and extending the utilities to them remains open. A complementary direction is to elicit the preferences of prosumers over the schemes of Table~\ref{tab:KSsummary}, and their perception of the fairness of these schemes.

\section*{Ethical evaluation}

The alignment of the proposed solution with multiple (and possibly contrasting) ethical stances has been assessed via the LLM-based agentic tool EeVA \cite{eeva2026} developed by the Institute for Biomedical Ethics at the University of Basel. The evaluation commends that the approach turns implicit value judgments into explicit, auditable design choices, avoids unjustified interpersonal utility comparisons, and treats prosumers without discrimination. It also suggests four aspects to consider when applying the framework: whether to interpret the fallback as a non-negotiable right rather than a tunable parameter; a participatory process for selecting the two references; mechanisms to track fairness over time; and adjustments or compensation for vulnerable prosumers.

\section*{AI Usage Statement}
Claude (Anthropic) assisted in drafting and editing the text.

\bibliographystyle{IEEEtran}
\bibliography{references}

\end{document}